\documentclass[12pt]{article}
\usepackage[T1]{fontenc}
\usepackage{lmodern}
\usepackage{amsmath,amssymb,amsthm}
\usepackage{graphicx,booktabs,array}
\usepackage[margin=1.1in]{geometry}
\usepackage[font=small,labelfont=bf]{caption}
\usepackage{enumitem}
\usepackage{microtype}
\usepackage[hidelinks]{hyperref}

\newtheorem{proposition}{Proposition}
\numberwithin{equation}{section}
\setlist{itemsep=3pt,topsep=5pt}
\newcommand{\avg}[2]{\langle #1\rangle_{#2}}
\newcommand{\half}{\tfrac12}
\newcommand{\Kh}{\widehat K}
\DeclareMathOperator{\Var}{Var}
\DeclareMathOperator{\erfc}{erfc}

\title{Superconvergent Supersymmetric\\ Quantum Mechanics:\\[5pt]
\Large Hamiltonian Twists, Finite Orders and\\ Analytic Continuation}
\author{Arthur M. Berd\footnote{A.k.a. Arthur Mezhlumian}}
\date{December 29, 2026}

\begin{document}
\maketitle

\begin{abstract}
We study perturbation theory in Witten's supersymmetric quantum mechanics. Inspired by Kolmogorov--Arnold--Moser theory, we use Hamiltonian twists to construct a superconvergent perturbation series. Each twist modifies the superpotential, uses only the ground state of the current reference Hamiltonian, and improves both the energy and the wave function; the order of accuracy doubles at every step. The resulting iteration is a form of the Riccati--Newton method used in the nonlinearization procedure. We ask what a finite number of twists has actually summed. A diagrammatic rule identifies which terms of the ordinary perturbation series each twist contains, and an operator-valued continued fraction reproduces the successive twists exactly. We illustrate both exact termination and rapid approximate convergence with a sextic oscillator whose potential can form an asymmetric double well and whose ground state is known in closed form. Continuing its parameters into the complex plane, we show how a zero of the normalization integral can produce a pole in the response to a force while the energy itself remains constant. From the ground state alone we determine how many levels meet at this zero and how they split under the force. We find numerically that the poles of successive twist approximations approach a spectral branch point according to a simple scaling law.
\end{abstract}

\clearpage
{\small\tableofcontents}
\clearpage

\section*{Introduction}
\addcontentsline{toc}{section}{Introduction}

This paper recapitulates and expands the author's student paper from 1989, which was inspired by the account of Kolmogorov--Arnold--Moser theory~\cite{Kolmogorov1954,Arnold1963,Moser1962} in the review by Arnold, Kozlov and Neishtadt~\cite{Arnold1985}. What caught my attention in particular was the use of Kolmogorov's method of Hamiltonian twists to prove the stability of KAM tori by means of an exponentially convergent perturbation method.

It occurred to me that the same idea could be applied particularly neatly in supersymmetric quantum mechanics~\cite{Witten1981} (see a detailed review in~\cite{Cooper1995}). The two factors of the SUSY Hamiltonian depend on a single function, the superpotential. If we change this function so as to absorb the perturbation to first order, what remains of the perturbation is proportional to the negative square of the change we have just made. The SUSY factorization thus shows at a glance why the perturbative order doubles at every step, and why the resulting series is superconvergent.

The original student paper remained unpublished, as I soon learned that its results reproduced those of the nonlinearization procedure developed by Turbiner~\cite{Turbiner1984} (for earlier work along these lines see Zel'dovich~\cite{Zeldovich1956}, Polikanov~\cite{Polikanov1967} and Au~\cite{Au1980}). An application to stochastic dynamics appeared in my paper on temporal intermittency in Langevin systems~\cite{Mezhlumian1990EN} where the superconvergent perturbation method, applied to diffusion equations, enabled us to calculate nonlinear corrections to the temporal intermittency spectrum.

It was only a few years ago that I learned in a conversation with Igor Halperin that, as students, we had independently drawn inspiration from the same construction in classical dynamical systems. In papers published in 1995, Halperin~\cite{Halperin1995} and Scherer~\cite{Scherer1994} had explored closely related ideas connecting KAM theory with superconvergent perturbation methods in quantum mechanics. In particular, Halperin~\cite{Halperin1995} developed these perturbation methods in Yang--Mills quantum mechanics and obtained elegant results relevant to quantum chromodynamics.

\subsection*{The questions, and where they are answered}

The fact that the order doubles tells us how large the error is after a given number of twists. It does not tell us what the calculation has accomplished. Two twists, for example, give the correct energy through third order in the coupling. Have they learned nothing about the fourth order, or part of it, and if so which part? We shall return to this example repeatedly, because each section of the paper answers it in a different language.

\begin{itemize}
\item \textbf{Section 1} constructs the twist by completing a square, proves that the order doubles, and shows that the successive energies are variational upper bounds whose error can be written down exactly.
\item \textbf{Section 2} identifies the iteration with Newton's method for the Riccati equation. The missing part of the fourth order turns out to be a single product.
\item \textbf{Section 3} draws every term of the perturbation series as a binary tree. It is known that Newton's method selects trees by their Horton--Strahler rank~\cite{Pivoteau2012}. We apply this correspondence to the superpotential and to the energy, and so obtain a precise list of the diagrams that each twist has summed.
\item \textbf{Section 4} rewrites the same sum as a continued fraction whose entries are operators, one for each successive vacuum, and compares it with a conventional Pad\'e approximant.
\item \textbf{Section 5} puts everything to work on one physical system, a sextic oscillator with an exactly known ground state. Along one direction in its parameter space the method terminates after two steps. Along another it must work for its answer, and the way in which it does so in the complex plane reveals the nearest singularity of the spectrum.
\end{itemize}

It may help to say at the outset what is established and what is not. The order-doubling iteration, its interpretation as Newton's method, and the general theorem on tree rank are known. The identities of Sections 1--4 are exact, either as statements about formal power series or, at a fixed coupling, under the conditions listed in Section~\ref{sec:conditions}. In Section~\ref{sec:continuation} we prove that exactly two levels meet at the crossing, provided that one explicit integral is not zero, and we evaluate that integral numerically. The scaling law for poles in Section~\ref{sec:scaling} is derived for a scalar model and supported for the sextic oscillator by numerical evidence.

\paragraph{Use of artificial intelligence.} This research was conducted with extensive use of OpenAI GPT-6.3-Astra and Anthropic Claude Opus-5.6 AI models in the \href{http://XPT.ai}{XPT.ai} agentic teamwork environment. All ideas are the author's. Astra and Claude carried out the derivations and numerical computations, cross-validating and correcting each other's results. The author remains responsible for any remaining errors.

\section{Hamiltonian twists in supersymmetric quantum mechanics}

Adding a potential to a particle on the line does not change its kinetic energy. We shall exploit this fact by writing the Hamiltonian as a constant plus a product of two first-order operators. In such a product the derivative always appears with the same coefficient, and everything that distinguishes one problem from another is contained in a single function, the superpotential. Perturbing the Hamiltonian then means changing one function.

\subsection{Witten's supersymmetric quantum mechanics}

The basic construction starts with a real function $W(x)$, the \emph{superpotential}~\cite{Witten1981,Cooper1995}. In units $\hbar=m=1$ define
\begin{equation}
 A=\frac{\partial_x+W}{\sqrt2},\qquad
 A^\dagger=\frac{-\partial_x+W}{\sqrt2},\qquad
 Q^-=\begin{pmatrix}0&0\\A&0\end{pmatrix},\qquad Q^+=(Q^-)^\dagger .
\end{equation}
Each supercharge squares to zero, and their anticommutator is a pair of ordinary Schr\"odinger operators,
\begin{equation}\label{eq:susy}
 \{Q^+,Q^-\}=\begin{pmatrix}A^\dagger A&0\\0&AA^\dagger\end{pmatrix},
 \qquad
 \left.\begin{aligned}A^\dagger A\\ AA^\dagger\end{aligned}\right\}
 =-\half\partial_x^2+\half\bigl(W^2\mp W'\bigr).
\end{equation}
The term $W'$ appears because $\partial_x$ acts on $W$ in the product.

Two consequences matter to us. First, $\langle\phi,A^\dagger A\,\phi\rangle=\|A\phi\|^2\ge0$, so a normalizable solution of $A\psi=0$ has the lowest possible energy, zero. It is found by a single integration:
\begin{equation}\label{eq:vacuum}
 \psi(x)=C\exp\Bigl[-\int^xW(s)\,ds\Bigr].
\end{equation}
Second, all other levels of the two operators coincide, since $A^\dagger A\phi=e\phi$ with $e>0$ implies $AA^\dagger(A\phi)=e(A\phi)$. The vacuum is the exception, and it is the only state we shall need. Finding it requires a first-order equation rather than a second-order one.

\paragraph{Any bound ground state will do.}
The construction is less special than it looks. Take an ordinary Hamiltonian $H_0=-\half\partial_x^2+V_0$ on the line with a bound ground state $\psi_0$ of energy $E_0$. In one dimension $\psi_0$ has no zeros and can be chosen positive, so its logarithmic derivative is a regular function. Setting
\begin{equation}\label{eq:W0}
 W_0=-\frac{\psi_0'}{\psi_0}\qquad\text{we find}\qquad
 \half(W_0^2-W_0')=\frac{\psi_0''}{2\psi_0}=V_0-E_0 ,
\end{equation}
and therefore $H_0=E_0+A_0^\dagger A_0$. Every one-dimensional problem with a bound ground state can be factorized in this way.

There is an apparent circularity here. If we must know the ground state in order to write down the superpotential, what have we gained? The answer is that we need to know it only for the problem from which we start. The change of the superpotential produced by a perturbation can then be calculated from that one state, without reference to the rest of the spectrum.

\subsection{Perturbing the superpotential}\label{sec:twist}

We want the ground state of $H=H_0+gV$. The idea is not to expand it in powers of $g$ but to look for a better Hamiltonian to start from. Suppose that after some number $n$ of improvements we have arrived at a reference problem
\begin{equation}\label{eq:Hn}
 H_n=E_n+A_n^\dagger A_n,\qquad A_n=\frac{\partial_x+W_n}{\sqrt2},
\end{equation}
whose ground state $\psi_n$ is given by \eqref{eq:vacuum} with $W=W_n$. The part of the Hamiltonian that this reference problem fails to describe is a potential, which we call the residual:
\begin{equation}\label{eq:Rn}
 H=H_n+R_n(x),\qquad R_0=gV .
\end{equation}
Let us now change both the superpotential and the constant,
\begin{equation}
 W_{n+1}=W_n+u_n,\qquad E_{n+1}=E_n+d_n ,
\end{equation}
and see what becomes of the reference Hamiltonian. Expanding the square gives
\begin{equation}\label{eq:square}
 H_{n+1}=H_n+\Bigl[d_n+W_nu_n-\half u_n'\Bigr]+\half u_n^2 .
\end{equation}
The bracket is linear in the unknowns, and the last term is a square. We choose $u_n$ and $d_n$ so that the bracket absorbs the whole residual,
\begin{equation}\label{eq:linear}
 \boxed{\;d_n+L_nu_n=R_n,\qquad L_nu\equiv W_nu-\half u'\;}
\end{equation}
and only the square is left over:
\begin{equation}\label{eq:residual}
 \boxed{\;H=H_{n+1}+R_{n+1},\qquad R_{n+1}=-\half u_n^2.\;}
\end{equation}
This change of reference is the Hamiltonian twist. It is nothing more than completing a square. Nothing has been neglected, since \eqref{eq:residual} is an identity, and the new residual is quadratic in the correction we have just made.

\paragraph{Solving for the correction.}
Equation \eqref{eq:linear} contains two unknowns, a function and a number. Both are fixed by the requirement that the new state should still be normalizable at both ends of the line. Let $\rho_n=\psi_n^2$ be the normalized density of the current vacuum and write $\avg{F}{n}=\int\rho_nF\,dx$. Since $\rho_n'=-2W_n\rho_n$, multiplication by $\rho_n$ turns the left-hand side into a total derivative,
\begin{equation}\label{eq:total}
 \rho_n\,L_nu=-\half(\rho_nu)' .
\end{equation}
Integrating \eqref{eq:linear} over the whole line, with $\rho_nu_n$ vanishing at both ends, gives the energy shift; integrating from $x$ to infinity gives the function:
\begin{equation}\label{eq:solution}
 d_n=\avg{R_n}{n},\qquad
 u_n(x)=\frac{2}{\rho_n(x)}\int_x^\infty\rho_n(s)\bigl[R_n(s)-d_n\bigr]ds .
\end{equation}
The role of the constant is easy to see. A solution obtained by integrating from the right generally grows like $1/\rho_n$ on the left. Only one value of $d_n$ makes the integral over the whole line vanish and removes this growth, and that value is the familiar first-order energy correction.

We shall use the solution \eqref{eq:solution} so often that it deserves a symbol. For any source $F$ let $G_nF$ be the solution of
\begin{equation}\label{eq:G}
 L_n(G_nF)=F-\avg{F}{n}
\end{equation}
with $\rho_n\,G_nF\to0$ at both ends. Then $u_n=G_nR_n$. The operator $G_n$ does by one quadrature, in the vacuum of step $n$, what ordinary perturbation theory does by a sum over excited states.

\paragraph{One twist, as a recipe.} Given $W_n$, $E_n$ and $R_n$:
\begin{enumerate}[label=(\roman*)]
\item form the density $\rho_n\propto\exp(-2\int^xW_n)$;
\item average the residual to get $d_n=\avg{R_n}{n}$;
\item integrate once more to get $u_n=G_nR_n$;
\item set $W_{n+1}=W_n+u_n$, $E_{n+1}=E_n+d_n$ and $R_{n+1}=-\half u_n^2$.
\end{enumerate}
In terms of the supercharges the twist is a similarity transformation. With $f_n'=u_n$,
\begin{equation}\label{eq:charges}
 Q^-_{n+1}=e^{-f_n}Q^-_{n}\,e^{f_n},\qquad Q^+_{n+1}=e^{f_n}Q^+_{n}\,e^{-f_n},\qquad
 \psi_{n+1}\propto e^{-f_n}\psi_n .
\end{equation}

\subsubsection*{A displacement worked through twice}
The simplest example already shows a feature that will return in Section 5. Let a unit harmonic oscillator, $W_0=x$ and $E_0=\half$, be subjected to a constant force, so that $R_0=-fx$. The unperturbed density is even and the residual is odd, hence $d_0=0$. Equation \eqref{eq:linear} is solved by a constant, $u_0=-f$. After one twist
\begin{equation*}
 W_1=x-f,\qquad \psi_1\propto e^{-(x-f)^2/2},\qquad E_1=\half,\qquad R_1=-\half f^2 .
\end{equation*}
The state has moved to its correct position, while the energy has not changed at all. The missing energy sits in the residual, which is now a constant. The second twist therefore gives $d_1=-\half f^2$ and $u_1=0$. The first twist corrects the state and leaves the energy alone, and the second does exactly the reverse. In both quantities the answer is now exact.

\subsubsection*{The order doubles at every step}
In general the residual depends on position and the process does not stop. Its rate of convergence follows at once from \eqref{eq:residual}.

\begin{proposition}\label{prop:order}
Let the ground state of $H_0$ be isolated. As formal power series in $g$, the residual after $n$ twists satisfies $R_n=O(g^{2^n})$. The corrections $u_n$ and $d_n$ are of the same order, and $E_n$ agrees with the exact ground energy through degree $2^n-1$.
\end{proposition}
\begin{proof}
Initially $R_0=gV=O(g)$. If $R_n=O(g^{2^n})$, then by \eqref{eq:solution} so are $d_n$ and $u_n$, because the constant term of $\rho_n$ is $\rho_0>0$ and the division introduces no negative powers of $g$. Hence $R_{n+1}=-\half u_n^2=O(g^{2^{n+1}})$. Finally, $H$ and $H_n$ differ only by $R_n$, so their ground energies agree through degree $2^n-1$.
\end{proof}

The energy is therefore correct through degree $1,3,7,15,\dots$ after $1,2,3,4,\dots$ twists. This is the quantum counterpart of the accelerated convergence in KAM theory, and it has the same origin: each correction is computed relative to the most recent reference problem and never relative to the original one.

\subsection{The energies as upper bounds}\label{sec:bounds}

The twist has a second property, which holds at a fixed coupling and makes no reference to powers of $g$.

\begin{proposition}\label{prop:bound}
Let $E$ and $W$ be the exact ground energy and superpotential of $H$, and let $\psi_n$ be a real, normalized reference state in the form domain of $H$ for which the boundary terms vanish. Then
\begin{equation}\label{eq:bound}
 E_{n+1}=\langle\psi_n,H\psi_n\rangle ,\qquad
 E_{n+1}-E=\half\,\avg{(W-W_n)^2}{n} .
\end{equation}
Moreover $E_{n+1}-E_n=-\half\avg{u_{n-1}^2}{n}$ for $n\ge1$, so that $E_1\ge E_2\ge E_3\ge\dots\ge E$.
\end{proposition}
\begin{proof}
Since $H_n\psi_n=E_n\psi_n$, we have $\langle\psi_n,H\psi_n\rangle=E_n+\avg{R_n}{n}=E_n+d_n=E_{n+1}$. For the second identity factorize the exact problem, $H-E=A^\dagger A$ with $A=(\partial_x+W)/\sqrt2$. Because $\partial_x\psi_n=-W_n\psi_n$, we get $A\psi_n=(W-W_n)\psi_n/\sqrt2$, and the norm of this vector is the stated average. The last statement is $d_n=\avg{R_n}{n}$ with $R_n=-\half u_{n-1}^2$.
\end{proof}

The proposition explains a lag that we have already seen in the displaced oscillator. The energy $E_{n+1}$ is the expectation of the full Hamiltonian in the state $\psi_n$ of the \emph{previous} step. The state is always one step ahead of its energy. It also tells us what the energy error measures: the squared error of the superpotential, weighted by the current density. An energy that looks excellent may still conceal a poor wave function wherever that density is small.

\subsection{Necessary conditions for convergence}\label{sec:conditions}

Doubling the formal order does not guarantee convergence at a given value of $g$, because it says nothing about the size of the coefficients. Two things must be checked separately.

\paragraph{The corrected states must exist.} With $f_n'=u_n$ the next state is
\begin{equation}\label{eq:norm}
 \psi_{n+1}=Z_{n+1}^{-1/2}\,e^{-f_n}\psi_n,\qquad
 0<Z_{n+1}=\int\rho_n\,e^{-2f_n}dx<\infty ,
\end{equation}
and it must satisfy the boundary conditions used in the factorization. The danger lies in the tails. Consider a correction to the superpotential proportional to $gx^3$. Near the center of a Gaussian it is as small as we please, but at a sufficient distance it dominates the original $W_0=x$ however small $g$ may be. It contributes a quartic term to the exponent, and the sign of that term decides whether the new state is normalizable. A calculation performed order by order at fixed $x$ cannot see this.

\paragraph{The corrections must be summable.} By Proposition~\ref{prop:bound} the energies decrease from the first twist onwards. If $H$ is bounded below they must converge, and
\begin{equation}
 \sum_{n\ge1}\avg{u_{n-1}^2}{n}<\infty .
\end{equation}
This does not yet identify the limit with the true ground energy. For that one needs control of the states. It is sufficient, for example, that $\psi_n$ converge in norm and that $\|(H-E_n)\psi_n\|\to0$. The limit is then a nonnegative eigenfunction of $H$, and only the ground state has no zeros.

\begin{table}[t]
\centering\small
\caption{Notation used throughout. The index $n$ counts completed twists.}\label{tab:notation}
\begin{tabular}{@{}ll@{}}
\toprule
$H_n=E_n+A_n^\dagger A_n$ & reference Hamiltonian after $n$ twists, with superpotential $W_n$\\
$\psi_n,\ \rho_n,\ \avg{\cdot}{n}$ & its ground state, normalized density and vacuum average\\
$R_n=H-H_n$ & residual potential; $R_0=gV$ and $R_{n+1}=-\half u_n^2$\\
$u_n,\ d_n$ & increments of superpotential and energy made by twist $n+1$\\
$L_nu=W_nu-\half u'$ & linear operator of the twist\\
$G_n$ & its inverse on centered sources, Eq.~\eqref{eq:G}; $G\equiv G_0$\\
$w=W-W_0,\ e=E-E_0$ & exact total changes, with Taylor coefficients $w_k,\ e_k$\\
$s_n=W_n-W_0,\ a_n=E_n-E_0$ & total changes accumulated in $n$ twists\\
\bottomrule
\end{tabular}
\end{table}

\section{Nonlinearization and the Riccati--Newton method}

We have obtained an iteration without ever writing a perturbation series. In what sense, then, is it perturbation theory? The answer is that the twist and the ordinary series are two ways of solving the same equation. They differ in a single decision: when to change the operator on its left-hand side.

\subsection{Nonlinearization through logarithmic derivatives}

Turbiner's nonlinearization procedure~\cite{Turbiner1984} replaces the Schr\"odinger equation by an equation for the logarithmic derivative of the ground state. This makes perturbation theory possible without any knowledge of the excited states. With $W=-\psi'/\psi$ the exact ground-state equation is the Riccati equation
\begin{equation}\label{eq:riccati}
 E+\half(W^2-W')=V_0+gV .
\end{equation}
Write $W=W_0+w$ and $E=E_0+e$. Subtracting the unperturbed equation leaves
\begin{equation}\label{eq:exact-w}
 e+L_0w=gV-\half w^2 .
\end{equation}
This is the exact problem. Its only difficulty is the square on the right.

\paragraph{One coefficient at a time.} The ordinary expansion treats the square as a source. Inserting $w=\sum g^kw_k$ and $e=\sum g^ke_k$ and matching powers of $g$,
\begin{equation}\label{eq:coeff}
 e_k+L_0w_k=\delta_{k1}V-\half\sum_{j=1}^{k-1}w_jw_{k-j} .
\end{equation}
Every order requires one solution with the \emph{same} operator $L_0$ and one average in the \emph{same} density $\rho_0$. The first few energies are
\begin{equation}\label{eq:e234}
 e_1=\avg{V}{0},\qquad e_2=-\half\avg{w_1^2}{0},\qquad e_3=-\avg{w_1w_2}{0},\qquad
 e_4=-\avg{w_1w_3}{0}-\half\avg{w_2^2}{0} .
\end{equation}

\paragraph{One twist at a time.} The twist instead linearizes the square about the current approximation. The derivative of the left-hand side of \eqref{eq:riccati} at $W_n$, in the direction $(d,u)$, is $d+W_nu-\half u'=d+L_nu$. Setting this equal to the current error $R_n$ is precisely Newton's method, and it is also precisely our equation \eqref{eq:linear}. The negative-square remainder is the second-order term that Newton's method leaves behind. The accelerated version of nonlinearization described by Turbiner just before his Eq.~(2.36) in~\cite{Turbiner1984} updates the logarithmic derivative in the same way, and for nodeless states it coincides with the twist.

The iteration can also be compared with the quasilinearization of the Riccati equation. In terms of $y_n=-W_n$, Eq.~\eqref{eq:linear} reads
\begin{equation}
 y_{n+1}'+2y_ny_{n+1}=y_n^2-2(E_{n+1}-V_0-gV) ,
\end{equation}
which is Eq.~(3) of Liverts, Mandelzweig and Tabakin~\cite{Liverts2006} with the energy chosen anew at each step. The iterates agree if the starting function, boundary conditions and energy prescription agree. What the factorization adds is an interpretation: every iterate is the exact vacuum of a definite Hamiltonian, and the error is a definite potential.

\subsection{What the second twist already contains}\label{sec:second}

We can now answer the question raised in the Introduction. The first twist gives $u_0=gw_1$, so that the operator of the second twist is $L_1=L_0+gw_1$. The second twist solves
\begin{equation}
 d_1+(L_0+gw_1)\,u_1=-\half g^2w_1^2 .
\end{equation}
Let us move the new term to the right, where it can be compared with the exact recursion \eqref{eq:coeff}:
\begin{equation}
 d_1+L_0u_1=-\half g^2w_1^2-gw_1u_1 .
\end{equation}
At second order the source is $-\half w_1^2$, which is the exact one, so $u_1=g^2w_2+\dots$. At third order it is $-w_1w_2$, again exact. At fourth order it is $-w_1w_3$, whereas the exact source is
\begin{equation}
 \underbrace{-\,w_1w_3}_{\text{in the second twist}}\;\;\underbrace{-\,\half w_2^2}_{\text{missing}} .
\end{equation}
The second twist can multiply its unknown correction by the \emph{first} correction as often as it likes, because the first correction has become part of the operator. It cannot multiply the unknown by itself. That product is the residual $R_2=-\half u_1^2=-\half g^4w_2^2+\dots$, and it is put aside for the third twist.

So two twists have supplied part of the fourth order, and also part of every order beyond it. To say which part we need a way of labelling terms by the products from which they were formed.

\section{Diagrammatic resummation}

\subsection{First order twisted vacuum}

Where do the higher orders in a twisted calculation come from? The second energy increment makes this visible. Since $u_0=gw_1$,
\begin{equation}\label{eq:d1}
 d_1=-\half g^2\int\rho_1\,w_1^2\,dx,\qquad
 \rho_1=\frac{\rho_0\,e^{-2gF}}{\avg{e^{-2gF}}{0}},\qquad F'=w_1 .
\end{equation}
The explicit factor $g^2$ is what order counting sees. But the average is taken in the \emph{twisted} vacuum $\rho_1$, which depends on $g$ through an exponential and its normalization. Expanded in $g$, this single integral contains contributions of every order. The twist has resummed a class of terms, and our task is to find out which.

The plan is as follows. We first make a catalogue of all the terms in the exact answer, evaluated in the original vacuum. We then rewrite the twist in the same vacuum, and compare.

\subsection{A diagram for each product}\label{sec:trees}

Apply $G=G_0$ to the exact equation \eqref{eq:exact-w}, and separately take its average in $\rho_0$. With the abbreviations
\begin{equation}\label{eq:BD}
 v=GV=w_1,\qquad B(a,b)=-\half G(ab),\qquad D(a,b)=-\half\avg{ab}{0} ,
\end{equation}
the exact problem becomes
\begin{equation}\label{eq:fixed}
 w=gv+B(w,w),\qquad e=ge_1+D(w,w) .
\end{equation}
Now solve the first equation by repeated substitution. Every time $w$ is replaced by the right-hand side, it either ends in a $v$ or splits into two further copies of $w$. The result is a sum over binary trees. A \emph{leaf} stands for $v$ and carries one factor of $g$. A \emph{join} stands for $B$: multiply the two incoming functions and apply $-\half G$. For the energy the rules are the same except at the root, where $D$ replaces $B$ and the final integration becomes an average.

\begin{figure}[t]\centering
\includegraphics[width=.95\linewidth]{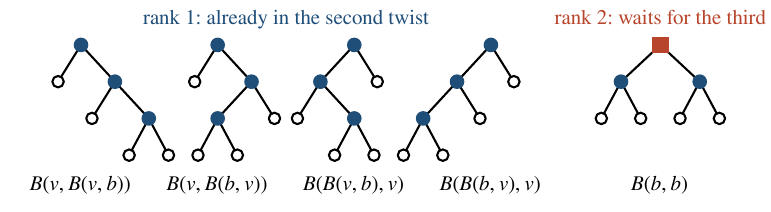}
\caption{The five ordered trees of fourth order. Open circles are leaves, each a factor $gv$. Filled symbols are joins. Every tree is read from the bottom up; its weight in the superpotential is written below it. In the energy the topmost $B$ is replaced by $D$. The square marks the only join of rank two, as defined in Section~\ref{sec:rule}.}\label{fig:trees}
\end{figure}

Writing $b=B(v,v)$ for the tree with two leaves, we obtain
\begin{equation}\label{eq:w-trees}
 w=gv+g^2b+2g^3B(v,b)+g^4\bigl[\,4B(v,B(v,b))+B(b,b)\,\bigr]+O(g^5) .
\end{equation}
The numerical factors count left and right orderings. At fourth order there are five ordered trees, shown in Figure~\ref{fig:trees}. Four of them are \emph{chains}, in which single leaves are attached one after another. The fifth is \emph{balanced}: it joins two copies of $b$. The four chains reproduce the product $-w_1w_3$ of Section~\ref{sec:second}, and the balanced tree is the missing $-\half w_2^2$.

These trees organize the expansion of a logarithmic derivative. They are not in one-to-one correspondence with the diagrams of a resolvent expansion.

\subsection{Returning to the original vacuum}

The second twist performs its integration in the vacuum $\rho_1$, whereas our trees are defined in the vacuum $\rho_0$. To compare them we must express the twist through $G_0$. This is easier than it sounds, because $L_n$ differs from $L_0$ only by multiplication by the accumulated change $s_n=W_n-W_0$:
\begin{equation}
 L_nu=L_0u+s_nu .
\end{equation}

After $n+1$ twists the reference problem is $H_{n+1}$, and $H=H_{n+1}-\half u_n^2$. Writing $H_{n+1}$ in terms of the original factorization, as in \eqref{eq:square} but with $s_{n+1}$ in place of $u_n$, we have
\begin{equation*}
 gV=a_{n+1}+L_0s_{n+1}+\half s_{n+1}^2-\half(s_{n+1}-s_n)^2 .
\end{equation*}
The two squares of $s_{n+1}$ cancel, leaving
\begin{equation}\label{eq:mixed}
 gV=a_{n+1}+L_0s_{n+1}+s_ns_{n+1}-\half s_n^2 .
\end{equation}
Applying $G$ and averaging in $\rho_0$ as before,
\begin{align}
 s_{n+1}&=gv+2B(s_n,s_{n+1})-B(s_n,s_n),\label{eq:iterate-s}\\
 a_{n+1}&=ge_1+2D(s_n,s_{n+1})-D(s_n,s_n).\label{eq:iterate-a}
\end{align}
These should be compared with the exact equations \eqref{eq:fixed}. In place of $B(w,w)$ the twist has a mixed product, in which at least one factor is the \emph{known} approximation $s_n$. This is the whole difference between the twist and the exact solution, and it determines everything that follows.

For $n=1$, for instance, $s_1=gv$ and
\begin{equation}
 s_2=gv+g^2b+2gB(v,\,s_2-gv) .
\end{equation}
Starting from $g^2b$, each substitution attaches one more leaf on the left or on the right. This produces all chains, of any length, and nothing else. The second twist is the sum of all chains.

\subsection{The selection rule}\label{sec:rule}

To state the general result we need a measure of how strongly a tree branches. Its height will not do, since a chain can be as tall as we like and is still simple. The relevant notion is the \emph{Horton--Strahler rank}, introduced for river networks and used in the combinatorial theory of Newton's method by Pivoteau, Salvy and Soria~\cite{Pivoteau2012}. A leaf has rank zero. A join whose two branches have ranks $i$ and $j$ has
\begin{equation}
 \text{rank}=\begin{cases}\max(i,j),& i\neq j,\\ i+1,& i=j.\end{cases}
\end{equation}
The rank increases only when two branches of equal complexity meet. A chain of any length has rank one, because every added leaf has rank zero. The balanced tree in Figure~\ref{fig:trees} has rank two.

\begin{proposition}\label{prop:rank}
After $n$ twists, $s_n$ and $a_n$ are the sums of all ordered trees of rank less than $n$, each counted exactly once.
\end{proposition}
\begin{proof}
For $n=0$ both sums are empty. Suppose the statement holds for $s_n$, and build up $s_{n+1}$ from \eqref{eq:iterate-s} in order of increasing number of leaves. The single leaf occurs once. Consider a join of two branches, which have fewer leaves and are therefore already accounted for. The term $2B(s_n,s_{n+1})$ represents the two orders $B(s_n,s_{n+1})+B(s_{n+1},s_n)$. It supplies the join provided both branches have rank at most $n$ and at least one of them has rank less than $n$. If both have rank less than $n$ the join is supplied twice, and $-B(s_n,s_n)$ removes one copy. If both have rank $n$ it is not supplied at all. But these are exactly the conditions for the join to have rank at most $n$. The argument for $a_{n+1}$ is identical, with $D$ in place of $B$ at the root.
\end{proof}

\paragraph{The first tree to be missed.} A tree of rank $n$ has at least $2^n$ leaves, and has exactly $2^n$ only if it is perfectly balanced at every level. The first omission after $n$ twists is therefore a single tree. With $b_0=v$ and $b_{j+1}=B(b_j,b_j)$, so that $b_1=b$,
\begin{equation}
 w-s_n=g^{2^n}b_n+O(g^{2^n+1}),\qquad
 e-a_n=-\half g^{2^n}\avg{b_{n-1}^2}{0}+O(g^{2^n+1})\quad(n\ge1) .
\end{equation}
This recovers Proposition~\ref{prop:order} and adds the coefficient of the leading error. The coefficient is negative, in agreement with the variational bound of Proposition~\ref{prop:bound}.

Table~\ref{tab:trees} shows how much is included beyond the guaranteed order. The third twist is guaranteed only through seven leaves, yet at eight leaves it misses just one tree out of 429. The table counts trees and does not weigh them, so it should not be read as an estimate of the error.

\begin{table}[t]\centering\small
\caption{Number of ordered trees with a given number of leaves, that is, contributing at a given order in $g$, and how many of them are contained in two and in three twists.}\label{tab:trees}
\begin{tabular}{@{}lrrrrrrrr@{}}
\toprule
Order in $g$ & 1&2&3&4&5&6&7&8\\\midrule
All trees&1&1&2&5&14&42&132&429\\
Two twists (rank $<2$)&1&1&2&4&8&16&32&64\\
Three twists (rank $<3$)&1&1&2&5&14&42&132&428\\
\bottomrule
\end{tabular}
\end{table}

\section{Hamiltonian twists as continued fractions}

The trees tell us which products each twist contains. They do not tell us how to compute the sum, which after all contains infinitely many of them. In this section we find a finite expression for it. The key is that successive corrections are related by a linear operation.

\subsection{Operator representation of the twists}

\subsubsection*{What does one more level add?}
From the second twist onwards the residual is minus half the square of the preceding correction, so that $u_j=G_jR_j=-\half G_j(u_{j-1}\,u_{j-1})$. Regard one of the two factors $u_{j-1}$ as fixed, and the other as a variable $f$. The expression is then linear in $f$. We define
\begin{equation}\label{eq:K}
 \boxed{\;K_jf=-\half\,G_j(u_{j-1}f),\qquad\text{so that}\qquad u_j=K_ju_{j-1}\quad(j\ge1).\;}
\end{equation}
In words, $K_j$ multiplies its argument by the last correction and integrates once in the current vacuum. The iteration as a whole remains nonlinear, because $K_j$ depends on everything that happened before step $j$. But once that history is known, the next correction follows from the last one by a linear operator. Iterating,
\begin{equation}\label{eq:sum}
 W_N-W_0=\bigl(I+K_1+K_2K_1+\dots+K_{N-1}\cdots K_2K_1\bigr)u_0 .
\end{equation}
The rightmost operator acts first. The order matters: $K_2$ integrates in a vacuum that does not exist until $K_1$ has acted.

\subsubsection*{From branching to a linear operator}
It is instructive to see the trees inside $K_j$. The source $u_{j-1}^2$ joins two sums of trees of rank $j-1$, and so produces trees of rank $j$. The solution operator $G_j$ then dresses them. From $L_j=L_0+s_j$ one finds
\begin{equation}\label{eq:dress}
 G_j=(I-T_j)^{-1}G,\qquad T_jf=2B(s_j,f)=-G(s_jf) ,
\end{equation}
and in the geometric series $I+T_j+T_j^2+\dots$ each factor $T_j$ attaches one tree of lower rank, on either side. Attachments of lower rank do not raise the rank. This is how an integration in the updated vacuum sums infinitely many diagrams at one stroke: $u_j$ is the sum of \emph{all} trees of rank exactly $j$.

\paragraph{Scope.} As statements about formal power series these identities require only that the averages exist and that the boundary terms vanish, so that $\rho_0\,G_jF\to0$ at both ends. At a fixed coupling the vacua must in addition be normalizable, and the existence of any inverse operator must be checked separately.

\subsection{The ordered fraction}

A sum of the form \eqref{eq:sum} can always be written as a continued fraction. For ordinary numbers this is a classical identity of Euler's; with two terms it reads
\begin{equation}\label{eq:euler}
 1+k_1+k_2k_1=\cfrac{1}{1-\cfrac{k_1}{1+k_1-\cfrac{k_2}{1+k_2}}} .
\end{equation}
We need its operator-valued version. Since operators do not commute, we must say on which side a denominator acts. We take each fraction bar to mean a left solve (see also~\cite{Doliwa2020}):
\begin{equation}
 X=\frac{P}{Q}\quad\Longleftrightarrow\quad QX=P .
\end{equation}

\begin{proposition}\label{prop:fraction}
Set $C_N=I$ and, for $j=N-1,\dots,1$,
\begin{equation}\label{eq:C}
 C_j=I-\frac{K_j}{K_j+C_{j+1}} .
\end{equation}
Then, whenever the indicated inverses exist, $W_N-W_0=\dfrac{u_0}{C_1}$. They always exist as formal power series in $g$.
\end{proposition}
\begin{proof}
Multiplying \eqref{eq:C} by $K_j+C_{j+1}$ from the left gives $(K_j+C_{j+1})C_j=C_{j+1}$, and hence
\begin{equation*}
 C_j^{-1}=C_{j+1}^{-1}(K_j+C_{j+1})=I+C_{j+1}^{-1}K_j .
\end{equation*}
Starting from $C_N^{-1}=I$ and applying this repeatedly builds up $C_1^{-1}=I+K_1+K_2K_1+\dots$, with every operator in its proper place. Formal invertibility follows from $K_j=O(g^{2^{j-1}})$, which makes the constant term of every denominator equal to $I$.
\end{proof}

For three twists the result is
\begin{equation}\label{eq:three}
 \boxed{\;W_3-W_0=\cfrac{u_0}{I-\cfrac{K_1}{I+K_1-\cfrac{K_2}{I+K_2}}}\;}
\end{equation}
Adding a twist adds one floor at the bottom of the fraction and leaves the operators already computed unchanged.

At a fixed coupling the sum \eqref{eq:sum} is the more robust of the two expressions. At depth two, for example, the fraction requires the inverse of $I+K_1$. If that operator happens to have a null vector, the fraction cannot be formed, although the sum is perfectly regular. A failed inversion is therefore not by itself evidence of a physical singularity, a point to remember when we go into the complex plane.

\subsubsection*{The energy in the same fraction}
The energy increment is computed from the same source, $d_j=-\half\avg{u_{j-1}^2}{j}$. We can carry it along by letting the operators act on pairs consisting of a function and a number:
\begin{equation}\label{eq:Khat}
 \Kh_j\binom{f}{\epsilon}=-\half\binom{G_j(u_{j-1}f)}{\avg{u_{j-1}f}{j}},\qquad
 \binom{u_j}{d_j}=\Kh_j\binom{u_{j-1}}{d_{j-1}} .
\end{equation}
The result does not depend on $\epsilon$, because shifting the zero of energy has no effect on the next vacuum. Proposition~\ref{prop:fraction} holds with $\Kh_j$ in place of $K_j$, and a single fraction now delivers both the superpotential and the energy:
\begin{equation}\label{eq:both}
 \binom{W_N-W_0}{E_N-E_0}=\frac{Y_0}{\widehat C_1},\qquad Y_0=\binom{u_0}{d_0} .
\end{equation}

\subsection{Checking the convergents against the twists}

At depth one the fraction is just $Y_0$, and we recover ordinary first-order perturbation theory. At depth two, with $u_0=gv$,
\begin{equation}
 W_2-W_0=gv-\half g^2G_1(v^2),\qquad E_2-E_0=ge_1-\half g^2\avg{v^2}{1} .
\end{equation}
The second formula is \eqref{eq:d1}. To read off its diagrams, expand $G_1$ by means of \eqref{eq:dress} with $T_1f=2gB(v,f)$:
\begin{equation}\label{eq:E2trees}
 E_2-E_0=ge_1+g^2D(v,v)+2g^3D(v,b)+4g^4D(v,B(v,b))+O(g^5) .
\end{equation}
The four chains are all there, and the balanced tree is not. The next floor of the fraction adds $\Kh_2\Kh_1Y_0$, whose energy component begins with $g^4D(b,b)$. This is the missing tree.

The three descriptions agree, and each has its use. The twist tells us how to compute. The trees tell us what has been summed. The fraction exhibits the result in closed form and shows how it changes when a step is added. It does not provide a shortcut: to construct $K_j$ one still needs the vacuum at step $j$. Whether its entries can be obtained directly from $H_0$ and $V$, without passing through the intermediate vacua, is an open question.

\subsection{What would a Pad\'e approximant predict?}

A continued fraction in $g$ immediately suggests Pad\'e approximants. Halperin~\cite{Halperin1995} connected the quantum version of Kolmogorov's transformations with operator Pad\'e expansions, in which the coupling enters through the energy denominators. In our case it enters through vacuum integrals. Are the results the same?

A conventional Pad\'e approximant $[L/M]$ of a series $E(g)=\sum e_kg^k$ is a ratio of polynomials of degrees $L$ and $M$ chosen to reproduce the first $L+M+1$ coefficients~\cite{Baker1981}. It knows nothing beyond those coefficients. The twist knows the potential itself. A fair comparison is to give both the same information through some order and ask each to predict the next coefficient.

Take the quartic oscillator $H=-\half\partial_x^2+\half x^2+gx^4$. From $W_0=x$ one finds $v=x^3+\frac32x$, and with $F=\frac14x^4+\frac34x^2$ the energy after two twists is a ratio of integrals,
\begin{equation}
 E_2=\frac12+\frac34g-\frac{g^2}{2}\,
 \frac{\int v^2e^{-x^2-2gF}dx}{\int e^{-x^2-2gF}dx}\qquad(g\ge0) .
\end{equation}
This is not a rational function of $g$. Its expansion begins
\begin{equation}
 E_2=\tfrac12+\tfrac34g-\tfrac{21}{8}g^2+\tfrac{333}{16}g^3-\tfrac{6363}{32}g^4+\dots ,
\end{equation}
and is exact through third order, as it must be. The Pad\'e approximant that matches the same four coefficients is
\begin{equation}
 [2/1]=\frac12+\frac34g-\frac{\frac{21}{8}g^2}{1+\frac{111}{14}g} .
\end{equation}
Their predictions for the fourth coefficient differ:
\begin{center}\small
\begin{tabular}{@{}lrr@{}}
\toprule
& exact fraction & value\\\midrule
Pad\'e $[2/1]$ & $-36963/224$ & $-165.01$\\
Second twist (four chains) & $-6363/32$ & $-198.84$\\
Balanced tree $D(b,b)$ & $-5433/128$ & $-42.45$\\
Exact (chains and balanced tree) & $-30885/128$ & $-241.29$\\
\bottomrule
\end{tabular}
\end{center}
Pad\'e continues a sequence of numbers; the twist sums a definite set of products of functions, and we know exactly which one it has left out. Here the twist comes closer, but a single coefficient does not establish a general ranking at finite coupling.

\section{The sextic oscillator: from a moving vacuum to complex poles}

Suppose that we deform a double well until most of the probability has moved from one side to the other. How much has the energy changed? In the example of this section the answer is exactly zero. Anyone who judged the calculation by the energy alone would conclude that nothing had happened.

The example has two parameters, and they play different roles. The first, $c$, tilts the well in such a way that the ground state remains known in closed form. It provides an exact answer against which every step of the method can be checked. The second, $t$, is an ordinary uniform force. It destroys the exact solution and gives the method a real problem to solve. We shall take each construction of Sections 1--4 in turn and see what it says about this system, and then let the parameters become complex.

\subsection{Parameterizing a solvable sixth-order potential}\label{sec:well}

Instead of choosing a potential and looking for its ground state, we choose the superpotential:
\begin{equation}\label{eq:Wc}
 W_c=x^3-x+c .
\end{equation}
With $A_c=(\partial_x+W_c)/\sqrt2$ the Hamiltonian is
\begin{equation}\label{eq:Hct}
 H(c,t)=A_c^\dagger A_c+\half t\,x ,
\end{equation}
which describes a particle in the sixth-order potential
\begin{equation}
 V(x;c,t)=\half\bigl[x^6-2x^4+2c\,x^3-2x^2+(t-2c)\,x+1+c^2\bigr] .
\end{equation}
We define the force with a factor $\half$, so that $t$ is twice its strength. At $c=t=0$ this is a symmetric double well with a maximum at the origin and minima at $x^2=(2+\sqrt{10})/3$.

Without the force the ground state follows from \eqref{eq:vacuum} by one integration,
\begin{equation}\label{eq:psic}
 \psi_c=e^{-x^4/4+x^2/2-cx},\qquad H(c,0)\,\psi_c=0 .
\end{equation}
It is normalizable for every $c$, and its energy is zero for every $c$.

\begin{figure}[t]\centering
\includegraphics[width=\linewidth]{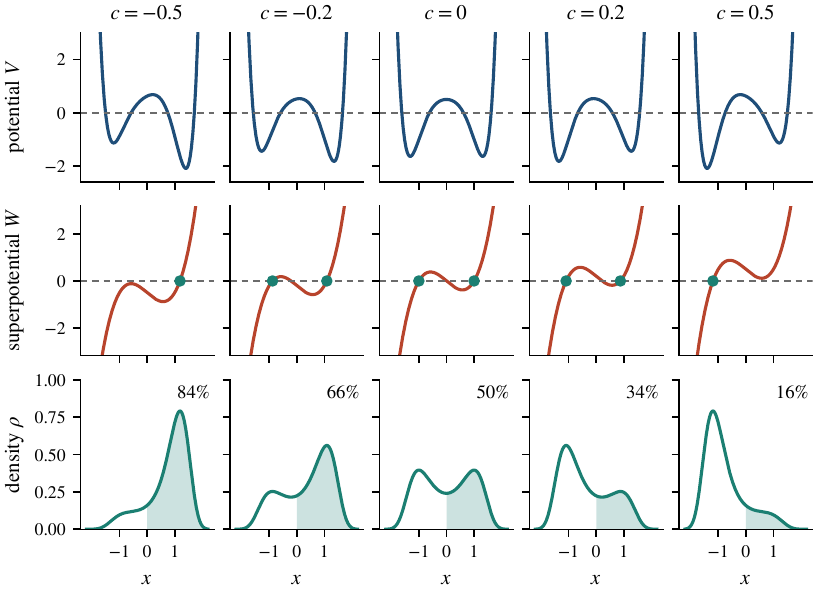}
\caption{The exactly solvable family at zero force. From left to right the parameter $c$ increases and the deeper well moves from the right to the left. \emph{Top:} the potential. \emph{Middle:} the superpotential; dots mark upward crossings of zero, which are the maxima of the density. \emph{Bottom:} the normalized density, with the probability of finding the particle at $x>0$ shaded and given as a percentage. The ground energy is zero in all five columns.}\label{fig:wells}
\end{figure}

Figure~\ref{fig:wells} shows what $c$ does. Reversing its sign reflects the picture, $V(-x;c,0)=V(x;-c,0)$, and the densities at mirror points are related by $\rho_c(x)/\rho_c(-x)=e^{-4cx}$. As $c$ goes from $-0.5$ to $0.5$ the probability on the right falls from 84 to 16 percent.

The middle row is worth a second look. Since $\rho_c'=-2W_c\rho_c$, the density has a maximum wherever $W_c$ crosses zero upwards. For $|c|<2/(3\sqrt3)\approx0.385$ there are two such points. At $c=\pm0.5$ there is only one, although the potential still has two wells. The minima of the potential and the maxima of the density are different things, and the superpotential keeps track of the latter.

A measure of the transfer that does not depend on where we divide the line is the mean position. Differentiating the normalized density gives $\partial_c\rho_c=-2(x-\avg{x}{c})\rho_c$, where now $\avg{\cdot}{c}$ is the average in $\rho_c$. Hence
\begin{equation}
 \frac{d\avg{x}{c}}{dc}=-2\Var_c(x)<0 .
\end{equation}
The vacuum moves steadily to the left, and moves fastest when it is most spread out, that is, when it is shared between the wells.

\subsection{Perturbations along the shape parameter \texorpdfstring{$c$}{c}}\label{sec:shape}

\subsubsection*{Why a single correction can move an entire vacuum}
Start from the symmetric well, $W_0=x^3-x$, and treat the change to $c\ne0$ as a perturbation. The residual is
\begin{equation}
 R_0=\half(W_c^2-W_0^2)=c\,W_0+\half c^2 .
\end{equation}
Since $W_0$ is odd its average vanishes, so $d_0=\half c^2$, and the equation for the correction, $L_0u_0=cW_0$, is solved by the constant $u_0=c$. One twist gives $W_1=x^3-x+c$, which is the exact answer.

The new state is $\psi_1=e^{-cx}\psi_0$. Expanded in $c$ this exponential contains all powers, yet it was produced by a single first-order calculation. The ordinary series for the state never ends. The twist ends at once, because the superpotential is linear in the parameter even though the wave function is not.

The residual is now the constant $R_1=-\half c^2$. As in the displaced oscillator of Section~\ref{sec:twist}, the second twist changes only the energy, and brings it from $\half c^2$ back to zero.

\subsubsection*{Going directly from the left well to the right}
A more striking experiment starts in the wrong well altogether. Take $c_0>0$, so that the initial vacuum with $W_L=x^3-x+c_0$ lies mostly on the left, and let the target be its mirror image with $-c_0$. Then
\begin{equation}
 R_0=-2c_0(x^3-x)=-2c_0W_L+2c_0^2 .
\end{equation}
The initial density is no longer symmetric, but the average of $W_L$ still vanishes, because $\rho_L'=-2W_L\rho_L$ integrates to zero. It follows that $d_0=2c_0^2$ and $u_0=-2c_0$, and the first twist gives the relocated vacuum exactly:
\begin{equation}
 \psi_R=e^{2c_0x}\,\psi_L,\qquad R_1=-2c_0^2 .
\end{equation}
For $c_0=\half$ the sequence is
\begin{center}\small
\begin{tabular}{@{}lccc@{}}
\toprule
& superpotential & probability at $x>0$ & energy $E_n$\\\midrule
Start & $x^3-x+\half$ & 0.158 & $0$\\
After one twist & $x^3-x-\half$ & 0.842 & $\half$\\
After two twists & $x^3-x-\half$ & 0.842 & $0$\\
\bottomrule
\end{tabular}
\end{center}
A single step has carried two thirds of the probability through the barrier. The intermediate energy $\half$ is not the energy of the new state. By Proposition~\ref{prop:bound} it is the expectation of the target Hamiltonian in the \emph{old} state, and it is large because that state was in the wrong place.

\subsubsection*{A harder test of the Newton step}
The two experiments above were exact because the correction was a constant. To see the method converge rather than terminate, we keep a target from the same family, $c=0.2$, but start from a worse guess: $W_0=x^3$, whose ground state has a single flat maximum at the origin and no knowledge of two wells. The residual is
\begin{equation}
 R_0=\half\bigl(-2x^4+2cx^3+x^2-2cx+1+c^2\bigr) .
\end{equation}
Since the exact energy is zero, $E_n$ is itself the error, and since the exact state is \eqref{eq:psic} we can also measure the error of the wave function.

\begin{figure}[t]\centering
\includegraphics[width=\linewidth]{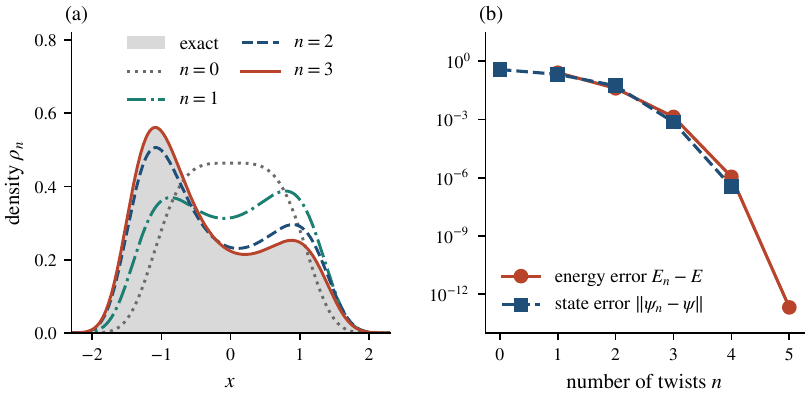}
\caption{Convergence from $W_0=x^3$ to the asymmetric double well with $c=0.2$. (a)~The density after $n=0,1,2,3$ twists; the exact density is shaded. (b)~The errors of the energy and of the state, on a logarithmic scale.}\label{fig:convergence}
\end{figure}

\begin{table}[t]\centering\small
\caption{Successive twists from $W_0=x^3$ towards $c=0.2$. The exact energy is zero.}\label{tab:shape}
\begin{tabular}{@{}cccc@{}}
\toprule
$n$ & $E_n$ & $\|\psi_n-\psi\|$ & probability at $x>0$\\\midrule
0 & --- & $0.377$ & 0.5000\\
1 & $0.258994$ & $0.212$ & 0.5014\\
2 & $0.0402314$ & $0.0547$ & 0.3883\\
3 & $0.00135961$ & $7.29\times10^{-4}$ & 0.3387\\
4 & $1.111\times10^{-6}$ & $3.45\times10^{-7}$ & 0.3390\\
5 & $2.1\times10^{-13}$ & & 0.3390\\
\bottomrule
\end{tabular}
\end{table}

The results are shown in Figure~\ref{fig:convergence} and Table~\ref{tab:shape}. The first twist discovers that there are two wells, but does not yet know which is the deeper one. The second finds the asymmetry and the third gets it almost right. From then on the number of correct digits roughly doubles at every step, and after five twists the energy is accurate to about $2\times10^{-13}$. The two curves in Figure~\ref{fig:convergence}(b) are linked by the exact identity \eqref{eq:bound}, which here reads
\begin{equation}
 E_{n+1}=\half\avg{(W_c-W_n)^2}{n} .
\end{equation}

\subsection{Turning on the force}\label{sec:force}

We now leave the solvable family. Set $c=0$, return to the exact symmetric vacuum $\rho_0\propto e^{-x^4/2+x^2}$, and apply the force: $R_0=\half t\,x$, so that $t$ plays the role of the coupling $g$ and $V=\half x$. A constant change of $W$ will not do this time, because it would generate a cubic term in the potential as well as a linear one. Reflection takes $t$ into $-t$, so the ground energy is even in $t$, and its first-order correction vanishes.

The first correction to the superpotential does not vanish. It is $u_0=tv$ with
\begin{equation}\label{eq:v}
 v(x)=\frac{1}{\rho_0(x)}\int_x^\infty s\,\rho_0(s)\,ds
 =\half\sqrt{\frac{\pi}{2}}\;e^{(x^2-1)^2/2}\,\erfc\Bigl(\frac{x^2-1}{\sqrt2}\Bigr) ,
\end{equation}
where the substitution $z=s^2$ reduces the integral to a Gaussian one. This function is even, positive and bounded. It is largest in the barrier region, where $v(0)\approx1.74$, and falls off like $1/2x^2$ outside the wells. Comparing $W_1=x^3-x+tv(x)$ with \eqref{eq:Wc}, we see that the force acts like a shift $c(x)=tv(x)$ that depends on position: it tilts the balance between the wells and leaves their outer walls alone. Because $v$ is bounded, the state after one twist is normalizable for every $t$.

\begin{table}[t]\centering\small
\caption{Ground energy of the symmetric sextic well in a uniform force: second-order perturbation theory, successive twists, and diagonalization of $H(0,t)$ in an oscillator basis.}\label{tab:force}
\begin{tabular}{@{}lccc@{}}
\toprule
& $t=0.5$ & $t=1$ & $t=2$\\\midrule
Second-order series & $-0.128259$ & $-0.513037$ & $-2.052148$\\
$E_2$ & $-0.099413$ & $-0.266174$ & $-0.614562$\\
$E_3$ & $-0.105035$ & $-0.312346$ & $-0.787759$\\
$E_4$ & $-0.105044$ & $-0.313285$ & $-0.807133$\\
$E_5$ & $-0.105044$ & $-0.313285$ & $-0.807280$\\
Diagonalization & $-0.105044$ & $-0.313285$ & $-0.807280$\\
\bottomrule
\end{tabular}
\end{table}

Table~\ref{tab:force} shows that the method now works for its answer and finds it. The energies decrease towards the exact value, as Proposition~\ref{prop:bound} requires. The three forces were chosen for a reason that will become clear only in Section~\ref{sec:scaling}. They all lie outside the region in which the ordinary perturbation series appears to converge, which ends near $|t|\approx0.466$. The twists are not troubled by this on the real axis.

\subsection{Diagrammatic resummation}

What have two twists learned about the force, and what have they missed? By Section~\ref{sec:trees} the superpotential through third order is $tv+t^2b+t^3h$, with
\begin{equation}
 b=B(v,v)=-\half G(v^2),\qquad h=2B(v,b)=-G(vb) .
\end{equation}
Here $v$ and $h$ are even functions of $x$ and $b$ is odd. The averages of odd functions vanish, and so do all odd orders of the energy. The first two nonzero coefficients in $E=\varepsilon_2t^2+\varepsilon_4t^4+\dots$ are
\begin{equation}
 \varepsilon_2=-\half\avg{v^2}{0}=-0.513037,\qquad
 \varepsilon_4=\underbrace{-\avg{vh}{0}}_{\text{four chains}}\;\underbrace{-\,\half\avg{b^2}{0}}_{\text{balanced}} .
\end{equation}

\begin{figure}[t]\centering
\includegraphics[width=.95\linewidth]{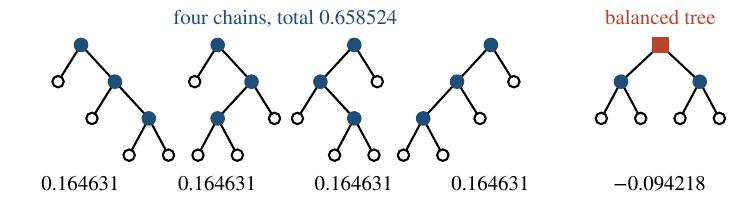}
\caption{The trees of Figure~\ref{fig:trees} evaluated for the sextic oscillator in a uniform force. Each open circle is now the function $v$ of Eq.~\eqref{eq:v}, and the number below each tree is its contribution to the coefficient of $t^4$ in the energy. The four chains are equal because the product of two functions does not depend on their order.}\label{fig:force-trees}
\end{figure}

Figure~\ref{fig:force-trees} gives the value of each diagram. To evaluate one, start at the bottom. The lowest pair of leaves gives $b$. In a chain, attaching a third leaf gives $-\half G(vb)=\half h$, and closing with the fourth leaf gives the energy $-\half\avg{v\cdot\half h}{0}$. Four orderings together give $-\avg{vh}{0}$. The balanced tree closes two copies of $b$ directly. The sums are
\begin{center}\small
\begin{tabular}{@{}lr@{}}
\toprule
Four chains, contained in the second twist & $0.658524$\\
Balanced tree, supplied by the third twist & $-0.094218$\\\midrule
Complete coefficient $\varepsilon_4$ & $0.564306$\\
\bottomrule
\end{tabular}
\end{center}

This can be tested without drawing any diagrams. The energy after two twists is a single integral, $E_2=-\half t^2\avg{v^2}{1}$, taken in the twisted vacuum. Evaluating it numerically at $t=0.01$, subtracting $\varepsilon_2t^2$ and dividing by $t^4$ gives $0.65841$, the value of the four chains and not the complete coefficient. The missing tree is the leading part of the next residual, $R_2=-\half t^4b^2+\dots$.

Along the exactly solvable direction the diagrams are present too, but they cancel trivially. There the first correction is a constant, and $G$ applied to a constant gives zero. Every tree with two or more leaves vanishes in the superpotential, which is the diagrammatic reason for the exact termination in Section~\ref{sec:shape}.

\subsection{Continued fractions}

The continued fraction of Section 4 tells the same two stories. In the notation of \eqref{eq:Khat}, each pair consists of a superpotential and an energy.

\paragraph{Along $c$ the fraction terminates.} Here $Y_0=(c,\half c^2)$. Since $G_1(1)=0$, the first operator gives $\Kh_1Y_0=(0,-\half c^2)$. The second correction to the superpotential vanishes, so $\Kh_2=0$ and the fraction ends at its second floor:
\begin{equation}
 \binom{W-W_0}{E-E_0}=\cfrac{Y_0}{I-\cfrac{\Kh_1}{I+\Kh_1}}=Y_0+\Kh_1Y_0=\binom{c}{0} .
\end{equation}

\paragraph{Along $t$ it continues.} Now $Y_0=(tv,0)$, and the first operator gives
\begin{equation}
 \Kh_1Y_0=-\half t^2\binom{G_1(v^2)}{\avg{v^2}{1}} .
\end{equation}
The lower entry is the integral that contained the four chains. The third convergent is
\begin{equation}
 \binom{W_3-W_0}{E_3-E_0}=\cfrac{Y_0}{I-\cfrac{\Kh_1}{I+\Kh_1-\cfrac{\Kh_2}{I+\Kh_2}}}
 =Y_0+\Kh_1Y_0+\Kh_2\Kh_1Y_0 .
\end{equation}
It can be read from the bottom up, just as the proof of Proposition~\ref{prop:fraction} builds it. The innermost combination equals $(I+\Kh_2)^{-1}$; inverting the next floor turns it into $I+(I+\Kh_2)\Kh_1$. The last term is new. Its energy component is $-\half\avg{u_1^2}{2}$, which starts with $-\half t^4\avg{b^2}{0}$, the balanced tree of Figure~\ref{fig:force-trees}. One more floor of the fraction is one more rank of trees.

The operators $\Kh_j$ depend on $t$ through the successive vacua, so that even a finite fraction is not a rational function of $t$. Where, then, are its singularities? This is the question to which we now turn.

\subsection{Analytic continuation}\label{sec:continuation}

Why should we care about complex values of $c$ and $t$, when the physical parameters are real? Because the behavior of a perturbation series on the real axis is governed by singularities away from it. The series in $t$ converges in a disc that reaches to the nearest of them. If we can see how a finite number of twists reproduces that singularity, we learn something that no comparison of energies on the real axis would tell us.

One point needs care before we start. On the real axis $\psi^2$ serves both as a probability density and as the integrating factor in \eqref{eq:total}. For complex parameters these are different functions. A probability density would be $\bar\psi\psi$, which involves the complex conjugate and is not analytic. The integrating factor is $\psi^2$, and it is this that must be kept. The price is that $\psi^2$ is now complex, and contributions from different regions of $x$ can cancel. The normalization integral can vanish.

\subsubsection*{A normalization that vanishes}
\begin{figure}[t]\centering
\includegraphics[width=\linewidth]{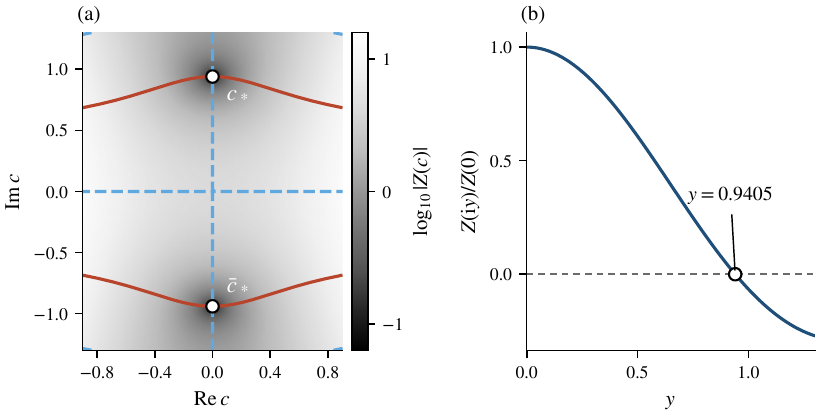}
\caption{The normalization integral $Z(c)$ of the exact family. (a)~Its modulus in the complex $c$-plane. The real part vanishes on the solid curves and the imaginary part on the dashed lines; zeros lie at their intersections. (b)~Its values along the imaginary axis, with the first zero.}\label{fig:normalization}
\end{figure}

The exact family shows this happening without any iteration. Consider
\begin{equation}\label{eq:Z}
 Z(c)=\int\psi_c^2\,dx=\int e^{-x^4/2+x^2-2cx}\,dx .
\end{equation}
The quartic term dominates for any complex $c$, so $Z$ is an entire function. On the imaginary axis, $c=iy$, it becomes the cosine transform of the symmetric density. This starts out positive, oscillates, and first changes sign at (Figure~\ref{fig:normalization})
\begin{equation}
 c_*=0.94048666\,i .
\end{equation}
As a check on the continuation, integrating $\partial_x\psi_c^2=-2W_c\psi_c^2$ over the line gives a differential equation in $c$ that the numerical $Z$ must satisfy:
\begin{equation}
 Z'''-4Z'-8c\,Z=0 .
\end{equation}

Does anything happen to the energy at $c_*$? Nothing at all. The state $\psi_c$ still solves its equation, and the energy is still zero. If we had looked for singularities by examining the energy along this path, we would have found none.

\subsubsection*{A pole in the response}
The effect appears as soon as we ask about a neighboring problem. Apply an infinitesimal force and compute the change of the energy. Differentiating $H\psi=E\psi$ with respect to $t$, multiplying by $\psi_c$ and integrating by parts gives the usual first-order formula, but with $\psi_c^2$ in place of a probability density:
\begin{equation}\label{eq:response}
 \left.\frac{\partial E}{\partial t}\right|_{t=0}
 =\frac{\int x\,\psi_c^2\,dx}{2\int\psi_c^2\,dx}=-\frac{1}{4}\,\frac{Z'(c)}{Z(c)} .
\end{equation}
The right-hand side is a logarithmic derivative. At a zero of $Z$ of multiplicity $m$ it has a pole with residue exactly $-m/4$. The zero at $c_*$ is simple, since $Z'(c_*)=4.835346\,i$. The energy is constant along the solvable family, yet its derivative \emph{across} the family diverges.

\subsubsection*{A crossing along one path and a fold along another}
What is the physical meaning of this pole? We shall show that at $c_*$ another level has come down to meet the ground state, that it is the only one to do so, and that the way in which the two levels separate again follows from quantities we already know.

The natural tool is the bilinear pairing $(f,g)=\int f g\,dx$, without complex conjugation. The Hamiltonian is symmetric with respect to it, $(f,Hg)=(Hf,g)$, for complex as well as for real parameters. Write $H_*=H(c_*,0)$ and $\psi_*=\psi_{c_*}$. The vanishing of the normalization means that
\begin{equation}
 (\psi_*,\psi_*)=Z(c_*)=0 .
\end{equation}

Consider first what this implies. Although $H_*$ is no longer self-adjoint, its Hilbert-space adjoint is $H(\overline{c_*},0)$, whose null space is spanned by $\overline{\psi_*}$. The Fredholm alternative therefore gives the solvability condition in terms of our bilinear pairing. The equation $H_*f=F$ has a decaying solution if and only if $(\psi_*,F)=0$. Since $\psi_*$ is now orthogonal to itself, we can take $F=\psi_*$ and solve
\begin{equation}\label{eq:chain}
 H_*\phi=\psi_* .
\end{equation}
So $H_*$ annihilates $\psi_*$, and $H_*^2$ annihilates $\phi$ as well. Zero is no longer a simple eigenvalue: at least two levels have merged. Could there be a third? That would require a function $\chi$ with $H_*\chi=\phi$, and hence $(\psi_*,\phi)=0$. Everything therefore depends on one number, which the factorization allows us to write down explicitly.

\begin{proposition}\label{prop:two}
Let $c_*$ be a simple zero of $Z(c)$, and let
\begin{equation}\label{eq:J}
 J=(\psi_*,\phi)=2\int_{-\infty}^{\infty}\frac{\sigma(x)^2}{\psi_*(x)^2}\,dx,\qquad
 \sigma(x)=\int_{-\infty}^{x}\psi_*(y)^2\,dy .
\end{equation}
If $J\neq0$, exactly two levels meet at $(c_*,0)$. With $s=c-c_*$, the square of their difference is
\begin{equation}\label{eq:disc}
 \boxed{\;\Delta=\ell_*^2s^2+\ell_*t+O(s^3,st,t^2),\qquad \ell_*=-\frac{Z'(c_*)}{J}\neq0.\;}
\end{equation}
\end{proposition}
\begin{proof}
\emph{The number of levels.} The term $x^6$ dominates all others in the potential at large $|x|$, whatever the complex values of $c$ and $t$. The spectrum is therefore discrete, and $H(c,t)$ is an analytic family of operators on a common domain~\cite{Kato1976}. A second-order equation on the line has at most one independent decaying solution at each end, so $\psi_*$ is the only eigenfunction at zero energy. It remains to find the length of the chain that starts with \eqref{eq:chain}.

Write $H_*=\widetilde A A$ with $A=(\partial_x+W_*)/\sqrt2$ and $\widetilde A=(-\partial_x+W_*)/\sqrt2$, where $W_*=W_{c_*}$, and put $\eta=A\phi$. Then \eqref{eq:chain} becomes $\widetilde A\eta=\psi_*$. Multiplying by $\psi_*$ and using $\psi_*'=-W_*\psi_*$ turns this into $(\psi_*\eta)'=-\sqrt2\,\psi_*^2$, with the solution
\begin{equation}
 \eta=-\sqrt2\,\frac{\sigma}{\psi_*} .
\end{equation}
It decays on the left by construction, and on the right because $\sigma(\infty)=Z(c_*)=0$. A second integration gives $\phi=-2\psi_*\int_0^x\sigma\psi_*^{-2}dy$, up to a multiple of $\psi_*$. Since $\sigma/\psi_*^2$ falls off like $|x|^{-3}$, this function decays as well. Now the pairing can be evaluated by moving one factor to the other side,
\begin{equation*}
 (\psi_*,\phi)=(\widetilde A\eta,\phi)=(\eta,A\phi)=(\eta,\eta)=J .
\end{equation*}
Adding a multiple of $\psi_*$ to $\phi$ does not change this value. If $J\neq0$ there is no $\chi$ with $H_*\chi=\phi$, and the chain ends. Zero is an eigenvalue of algebraic multiplicity exactly two.

\emph{The two levels nearby.} Because the eigenvalue is isolated, the two levels that emerge from it for small $s$ and $t$ remain separated from the rest of the spectrum. Their sum $T$ and product $P$ are analytic functions of $s$ and $t$, even where the energies themselves are not. The energies are the roots of $E^2-TE+P=0$.

At $(c_*,0)$ the Hamiltonian acts on the pair $(\psi_*,\phi)$ as the matrix $\left(\begin{smallmatrix}0&1\\0&0\end{smallmatrix}\right)$. Choose an analytic basis $e_1(t),e_2(t)$ of the spectral subspace at $s=0$ starting at this pair, and write $M(t)$ for the restricted matrix. Differentiating $He_1=M_{11}e_1+M_{21}e_2$ at zero gives
\[
 H_t\psi_*+H_*e_1'=M_{11}'\psi_*+M_{21}'\phi .
\]
Since $(\psi_*,H_*e_1')=(H_*\psi_*,e_1')=0$ and $(\psi_*,\psi_*)=0$, the motion of the basis drops out and $M_{21}'=(\psi_*,H_t\psi_*)/J$. Differentiating the determinant gives $P_t=-M_{21}'$. Hence
\begin{equation}
 \partial_tP(0,0)=-\frac{(\psi_*,\half x\,\psi_*)}{J}=\frac{Z'(c_*)}{4J} ,
\end{equation}
where we have used $Z'(c)=-2\int x\psi_c^2dx$.

Along $t=0$ one of the two energies is always zero, so $P(s,0)=0$, and $T(s,0)$ is the energy of the other level. Differentiating $E^2-TE+P=0$ with respect to $t$ along the zero level gives $\partial_tP=T\,\partial_tE$. By \eqref{eq:response}, $\partial_tE\simeq-1/(4s)$. Therefore $T(s,0)=-4s\,\partial_tP(0,0)+O(s^2)=\ell_*s+O(s^2)$ with $\ell_*=-Z'(c_*)/J$, and $\partial_tP(0,0)=-\ell_*/4$. Substituting in $\Delta=T^2-4P$ gives \eqref{eq:disc}.
\end{proof}

We verified both nonvanishing conditions by interval arithmetic. For $b\in[0.93,0.95]$ we obtained $Z(0.93i)>0>Z(0.95i)$ and
\[
 4.72<Z'(ib)/i<4.98,\qquad -5.85<J<-4.93
\]
where the bound on $J$ applies at the unique zero in this interval since $dZ(ib)/db<0$. We checked the enclosures with Arb at 120-bit precision on 2000 and 4000 panels of $[0,2]$, using reflection and bounding the tails by $|\psi_{ib}(x)^2|\le e^{-4-12(x-2)}$ for $x\ge2$ (see \texttt{programs/verify.py}). Direct quadrature gives
\begin{equation}
 J=-5.376981,\qquad \ell_*=-\frac{Z'(c_*)}{J}=0.8992678\,i .
\end{equation}
The number of levels that meet, and the coefficient that governs their separation, are thus obtained from two integrals over the exactly known ground state. No other state has to be computed.

Everything about the crossing can be read from \eqref{eq:disc}. Along $t=0$ the discriminant is the perfect square $T(s,0)^2$, and the two energies, $0$ and $\ell_*s+O(s^2)$, pass through each other analytically. At $s=0$ it is linear in $t$, and the energies separate as $\pm\half\sqrt{\ell_*t}$. This is a square-root branch point: following one level around $t=0$ brings us to the other. For a general small $s$ the levels meet on the curve $t=-\ell_*s^2+O(s^3)$. The pole in the response is the trace left on the solvable line by this nearby branch point, which approaches the line as $s\to0$.

\begin{figure}[t]\centering
\includegraphics[width=\linewidth]{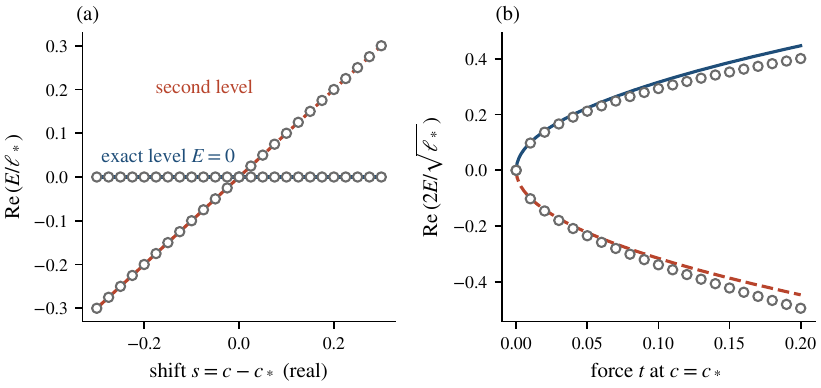}
\caption{The two levels nearest zero around the point $c_*$. Circles are eigenvalues computed in an oscillator basis, and curves are the leading terms of Eq.~\eqref{eq:disc}. (a)~Along the solvable family the levels cross. (b)~When the force is turned on at $c=c_*$ they separate like a square root. The common downward drift of the circles in (b) is the term linear in $t$ in the sum of the two energies. Each energy is divided by a constant complex factor, so that the leading behavior is real.}\label{fig:unfolding}
\end{figure}

Diagonalization in an oscillator basis, which does not use the integrals \eqref{eq:J}, provides an independent check (Figure~\ref{fig:unfolding}). The slope of the second level along the solvable family is $0.8992678\,i$, in agreement with $\ell_*$ to all the digits shown. The squared splitting at $c_*$ gives $\Delta/t=0.899268\,i$ for a small force, and along the solvable family $\Delta/s^2=-0.80869=\ell_*^2$. At $c_*$ two eigenvalues lie at zero, to within the accuracy of the calculation, and the next one is at a distance of $1.90$.

\subsubsection*{How a finite approximation acquires poles}
Now return to $c=0$ and let the force be complex. We expect the exact energy to have a square-root branch point where the two lowest levels meet. No finite number of twists can reproduce this directly. After $n+1$ twists the energy is
\begin{equation}\label{eq:NZ}
 E_{n+1}=E_n+\frac{\mathcal N_n}{Z_n},\qquad
 \mathcal N_n=\int R_n\psi_n^2\,dx,\qquad Z_n=\int\psi_n^2\,dx ,
\end{equation}
where $\psi_n$ is normalized by $\psi_n(0)=1$. As long as the preceding steps are regular, the only way for this expression to become singular is for $Z_n$ to vanish. A simple zero $p$ of $Z_n$ gives a simple pole, with residue
\begin{equation}
 \mathcal R=\frac{\mathcal N_n(p)}{Z_n'(p)} ,
\end{equation}
unless the numerator vanishes too, as it does in the exact family. So the exact energy has a branch point and its approximations have poles. This is just how rational functions imitate a square root: they place a line of poles along its cut, more and more densely towards the branch point. We should look for something similar here.

\subsection{Harmonic expansion and Pad\'e approximants}\label{sec:pade}

Halperin's Pad\'e program~\cite{Halperin1995} suggests two comparisons. In the first the twist \emph{is} a Pad\'e approximant. In the second it is not.

\paragraph{Near the bottom of a well.} Expand the potential about one of its minima $x_m$ and keep the quadratic term, $\half\kappa(x-x_m)^2$. The superpotential of a harmonic oscillator is linear, $W=a(x-x_m)$, and only its slope $a$ can change. Matching the quadratic terms in one twist gives $2a\,\delta a=\kappa-a^2$, that is,
\begin{equation}\label{eq:sqrt}
 a\;\longrightarrow\;\half\Bigl(a+\frac{\kappa}{a}\Bigr) .
\end{equation}
This is Newton's rule for the square root of $\kappa$. With $\kappa=a_0^2(1+\lambda)$ the first two iterates, in units of $a_0$, are
\begin{equation}
 f_1=1+\frac\lambda2,\qquad
 f_2=\frac{1+\lambda+\lambda^2/8}{1+\lambda/2}
 =1+\frac\lambda2-\frac{\lambda^2}{8}+\frac{\lambda^3}{16}+\dots ,
\end{equation}
and $f_2$ is exactly the $[2/1]$ Pad\'e approximant of $\sqrt{1+\lambda}$. The harmonic approximation knows nothing of tunneling between the wells, but it contains the essential point: the twist, reduced to a single number, is Newton's method for a square root, and a square root is what we have at the meeting of two levels.

\paragraph{The full energy.} The conventional procedure expands the energy in powers of $z=t^2$ and fits rational functions. The first approximant uses only the coefficients found above. It is
\begin{equation}
 [1/1]=\frac{\varepsilon_2z}{1-(\varepsilon_4/\varepsilon_2)z} ,
\end{equation}
with a pole at $z=\varepsilon_2/\varepsilon_4<0$, or $t=\pm0.953\,i$. Continuing the recursion \eqref{eq:coeff} through order $t^{20}$ gives the poles nearest to the origin on the positive imaginary axis:
\begin{center}\small
\begin{tabular}{@{}lccccc@{}}
\toprule
Approximant & $[1/1]$ & $[2/2]$ & $[3/3]$ & $[4/4]$ & $[5/5]$\\\midrule
$\operatorname{Im}t$ & 0.95349&0.57723&0.51754&0.49604&0.48574\\
\bottomrule
\end{tabular}
\end{center}
They move steadily down the imaginary axis. To see where they are heading, and to compare them with the poles of the twists, we need the position of the branch point itself.

\subsection{Scaling dependencies in the complex plane}\label{sec:scaling}

Diagonalization of $H(0,t)$ for complex $t$ shows that the two lowest levels, which are separated by $0.42294465$ at zero force, meet at
\begin{equation}\label{eq:tstar}
 t_*=0.46600882975\,i
\end{equation}
and at the complex conjugate point. This is the singularity towards which the Pad\'e poles are moving, and it explains the remark made below Table~\ref{tab:force}: the perturbation series cannot converge for $|t|>|t_*|$.

\subsubsection*{A local model for the spacing}
Can we predict how the poles of the twists will approach $t_*$? Near a branch point the problem reduces, to leading order, to finding a square root. Let us therefore study Newton's iteration for the scalar equation $\alpha^2=u$, where $u$ is a local coordinate that vanishes at the branch point and is proportional to $t-t_*$:
\begin{equation}
 \alpha_{n+1}=\half\Bigl(\alpha_n+\frac{u}{\alpha_n}\Bigr),\qquad
 \frac{\alpha_{n+1}-\sqrt u}{\alpha_{n+1}+\sqrt u}
 =\Bigl(\frac{\alpha_n-\sqrt u}{\alpha_n+\sqrt u}\Bigr)^{\!2} .
\end{equation}
The second form shows that the iteration merely squares a number, so it can be solved exactly. With $u=-\alpha_0^2\tan^2\theta$,
\begin{equation}
 \alpha_n=\alpha_0\tan\theta\,\cot(2^n\theta) .
\end{equation}
A zero of $\alpha_n$ becomes a pole of $\alpha_{n+1}$, just as a zero of $Z_n$ becomes a pole of $E_{n+1}$. The zeros nearest to the branch point are at $\theta=k\pi/2^{n+1}$ with $k=1,3,5,\dots$, and for small $\theta$ the poles and residues are
\begin{equation}\label{eq:law}
 \boxed{\;u_{n,k}\simeq-\Bigl(\frac{\pi\alpha_0}{2}\Bigr)^{\!2}\,\frac{k^2}{4^{n}},\qquad
 \mathcal R_{n,k}\simeq-\frac{\pi^2\alpha_0^3}{4}\,\frac{k^2}{8^{n}}\qquad(k=1,3,5,\dots).\;}
\end{equation}
The model makes three predictions. Each additional twist brings every pole four times closer to the branch point. It reduces every residue by a factor of eight. And at a given step the distances stand in the ratio of the odd squares, $1:9:25:\dots$, as do the residues. All of this holds for one scalar equation. The sextic oscillator has infinitely many degrees of freedom, and whether the others become negligible near $t_*$ is something we can test but have not proved.

\subsubsection*{Finding the collision from finite data}
\begin{figure}[t]\centering
\includegraphics[width=\linewidth]{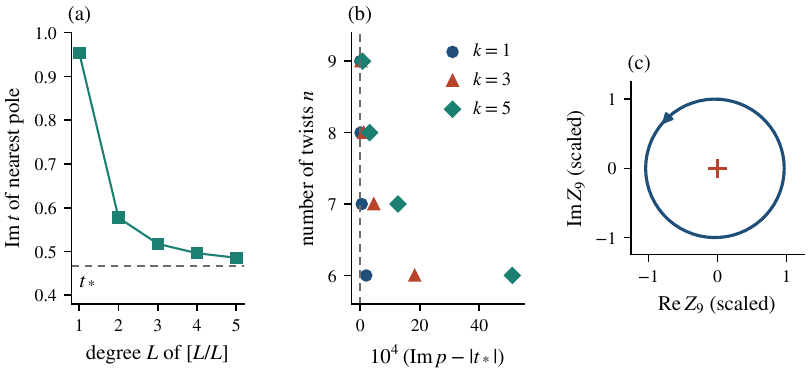}
\caption{Two ways of approaching the branch point $t_*$. (a)~The nearest pole of the diagonal Pad\'e approximants of the energy. (b)~The three nearest poles of the twist approximations; note the much finer scale. (c)~A check that a zero has been enclosed: as $t$ goes once around a small circle centered at $p_{9,1}$, the normalization $Z_9$ goes once around the origin (cross).}\label{fig:approach}
\end{figure}

\begin{figure}[t]\centering
\includegraphics[width=\linewidth]{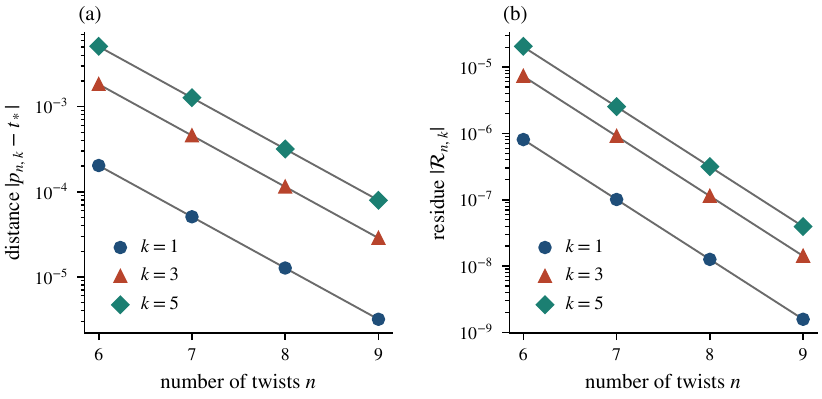}
\caption{Test of the scaling law \eqref{eq:law}. (a)~Distances of the poles from $t_*$. (b)~Magnitudes of their residues. The lines have the predicted slopes, factors of four and eight per twist, and the predicted offsets $1:9:25$. Only their overall height is fitted, to the point $k=1$, $n=9$.}\label{fig:scaling}
\end{figure}

We computed the zeros of $Z_n$ on the imaginary $t$-axis for six to nine twists, and followed the three nearest to $t_*$. Figure~\ref{fig:approach} shows them together with the Pad\'e poles, and Figure~\ref{fig:scaling} compares them with the scaling law. The numbers for the first family are
\begin{center}\small
\begin{tabular}{@{}cccccc@{}}
\toprule
$n$ & $\operatorname{Im}p_{n,1}$ & $|p_{n,1}-t_*|$ & ratio & $|\mathcal R_{n,1}|$ & ratio\\\midrule
6 & 0.466211808 & $2.030\times10^{-4}$ & & $8.085\times10^{-7}$ &\\
7 & 0.466059564 & $5.073\times10^{-5}$ & 4.00 & $1.010\times10^{-7}$ & 8.00\\
8 & 0.466021513 & $1.268\times10^{-5}$ & 4.00 & $1.262\times10^{-8}$ & 8.00\\
9 & 0.466012000 & $3.171\times10^{-6}$ & 4.00 & $1.578\times10^{-9}$ & 8.00\\
\bottomrule
\end{tabular}
\end{center}
The distances shrink by four and the residues by eight. At nine twists the three families stand in the ratios $1:9.000:25.003$ in distance and $1:9.001:25.008$ in residue.

The regularity can be turned around and used to find the branch point \emph{without} solving the spectral problem. Suppose that we did not know $t_*$.
\begin{itemize}
\item \emph{From two successive steps.} If the distance shrinks by exactly four, then $t_*\approx(4p_{9,1}-p_{8,1})/3=0.466008829701\,i$. This differs from the spectral value \eqref{eq:tstar} by about $5\times10^{-11}$.
\item \emph{From a single step.} If the first two poles are at distances $1$ and $9$ in common units, then $t_*\approx(9p_{8,1}-p_{8,3})/8=0.466008828\,i$. This is accurate to about $2\times10^{-9}$.
\end{itemize}
The same extrapolation predicts where the poles will be after one more twist. From the first two poles at $n=8$ we predicted the positions and residues of the first three at $n=9$. The largest discrepancy was $0.05$ percent of the distance to the branch point for the positions, and $0.03$ percent for the residues.

It should be said clearly what these numbers do and do not show. The first family was located by scanning the axis without using any knowledge of $t_*$, so its agreement with the spectral calculation is a genuine test. The families $k=3$ and $k=5$ were searched for near their expected positions, so for them the test is weaker. We examined only the neighborhood of one branch point, and we have not counted all the poles.

\paragraph{Two parameters, two lessons.} The two experiments of this section are complementary. Along the solvable direction the vacuum moves across the barrier while the energy stays constant, and only the response to a second perturbation betrays the nearby meeting of two levels. Along the force the energy itself has a branch point, and the finite approximations announce its position in advance through a regular sequence of poles.

\section*{Conclusions}
\addcontentsline{toc}{section}{Conclusions}

We began with a question about the choice of an unperturbed Hamiltonian. Once a first correction to the vacuum is known, why go on calculating with the old one? In a factorized Hamiltonian the correction can be absorbed into the superpotential, and the price of doing so is remarkably simple: what remains of the perturbation is minus half the square of the correction. From this one identity follow the doubling of the perturbative order, the equivalence with Newton's method for the Riccati equation, and a decreasing sequence of variational energies with an exact expression for their error.

We then asked what a finite number of steps has accomplished, and found the same answer in three forms. In terms of products, the second twist contains everything at fourth order except the square of the second-order correction. In terms of diagrams, $n$ twists sum all binary trees of Horton--Strahler rank less than $n$, and the first tree they miss is the perfectly balanced one. In terms of operators, each twist adds one floor to a continued fraction whose entries are built from the successive vacua. This fraction is not a Pad\'e approximant of the energy, although in the harmonic limit it reduces to one.

The sextic oscillator let us follow all of this in one physical system. Reversing its shape parameter moves two thirds of the probability from one well to the other without changing the energy, and one constant correction to the superpotential accomplishes the move. Starting from a state with a single maximum, five twists find the asymmetric double well with an energy error of about $2\times10^{-13}$. In a uniform force the four chains and the balanced tree can be evaluated one by one, and the twists converge well beyond the point where the ordinary series must fail.

In the complex plane the same example separates two things that are easily confused. A zero of the normalization integral need not be a singularity of the energy: along the solvable family the energy is constant, and the zero shows itself only as a pole in the response to a force, with a universal residue. At this zero exactly two levels meet, and two integrals over the known ground state determine how their crossing turns into a square-root branch point when the force is applied. We obtain the splitting without computing an excited state. For the force alone, the approximations have poles that converge on the branch point with distances proportional to $k^2/4^n$ and residues proportional to $k^2/8^n$, and the branch point can be located from them to ten decimal places.

Several questions remain open.
\begin{itemize}
\item The scaling law was derived for a scalar equation. To prove it for a Schr\"odinger operator one must show that the remaining degrees of freedom become negligible near the branch point.
\item The condition $J\neq0$ in Proposition~\ref{prop:two} was verified by interval arithmetic at one zero of the normalization. We do not know whether it holds at every zero, or for other exactly solvable families.
\item We have followed the three nearest families of poles. Their complete distribution, and the fate of the poles inherited from earlier steps, are not known.
\item The entries of the continued fraction are at present computed from the intermediate vacua. A direct construction from $H_0$ and $V$ would make it an independent tool.
\end{itemize}
What the examples suggest is that a finite sequence of twists carries more information than its formal order indicates: about the higher terms of the series, about the shape of the vacuum, and about singularities that lie away from the real axis.

\appendix
\section{Numerical methods}\label{app:numerical-methods}

All numbers quoted in Section 5 can be reproduced with the program \texttt{sextic\_study.py} that accompanies this paper; \texttt{figures.py} draws the figures.

\paragraph{Twists.} Each twist requires two integrations, Eq.~\eqref{eq:solution}. We used ten-point Gauss--Legendre quadrature on 320 equal panels covering $-4\le x\le4$. Integrating from $+\infty$ gives a large relative error in the left tail, where a vanishing integral is divided by a vanishing density. Since the total integral is zero, we integrate from the left for $x<0$ and from the right for $x>0$. With 160 panels the energies in Table~\ref{tab:shape} are unchanged through the fourth twist to the digits shown, and the fifth is $2.06\times10^{-13}$ instead of $2.07\times10^{-13}$. Differences of this size are at the level of rounding error, and we quote $2.1\times10^{-13}$.

\paragraph{Spectrum.} The Hamiltonian is a polynomial in $x$ and $\partial_x$ and becomes a band matrix in a harmonic oscillator basis. We used an oscillator of frequency 3 and 50, 100 and 140 basis states. The branch point $t_*$ was found as a zero of the squared difference of the two eigenvalues nearest zero, by Newton's method. The three bases agree to about $3\times10^{-11}$. In Section~\ref{sec:continuation} the splittings were computed with offsets of $10^{-3}$ and $10^{-4}$, and the slope of the second level from central differences.

\paragraph{The integral $J$.} The integral \eqref{eq:J} was computed with the same quadrature, with $\sigma$ accumulated from the nearer end of the line. Results for 160 and 320 panels on $[-4,4]$ and for 400 panels on $[-5,5]$ agree to thirteen significant digits. As an independent check we solved \eqref{eq:chain} as a matrix equation in the oscillator basis and evaluated $4(\psi_*,\half x\psi_*)/(\psi_*,\phi)$, which by the proof of Proposition~\ref{prop:two} equals $\ell_*$. With 60, 100 and 140 basis states it agrees with the quadrature to ten significant digits.

\paragraph{Poles of the approximations.} On the imaginary $t$-axis, reflection symmetry makes $Z_n$ real when $\psi_n(0)=1$, so its zeros can be found from changes of sign. In the original search the first family was located by scanning $0<\operatorname{Im}t<0.8$ for the first change of sign, and from the fourth twist onwards by scanning back from the preceding zero in forty steps of one fortieth of the previous displacement. A fixed coarse grid is not sufficient: at $n=6$ it found a zero near $0.52$ and overlooked the pair closest to $t_*$. The values quoted here were then recomputed by bracketing each zero and refining it with the quadrature described above. A circle of radius $0.12/4^{n}$ around the refined zero gives winding number one. The families $k=3$ and $k=5$ were bracketed around the positions suggested by \eqref{eq:law}. Residues were obtained from \eqref{eq:NZ} with a numerical derivative of $Z_n$.

\paragraph{Pad\'e approximants.} The coefficients through $t^{20}$ follow from \eqref{eq:coeff} by the same quadrature. The linear systems for the denominators and their roots were solved in forty-digit arithmetic.


\bibliographystyle{unsrt}
\bibliography{SuperconvergentQM}
\end{document}